\documentclass[%
superscriptaddress,
reprint,
nofootinbib,
nobibnotes,
amsmath,amssymb,
aps,
prd,
floatfix,
]{revtex4-1}
\usepackage{ragged2e}
\usepackage[utf8]{inputenc}
\usepackage{tikz}
\usetikzlibrary{shapes.geometric}
\usepackage{xcolor}
\usepackage{placeins}
\usepackage{verbatim}
\usepackage{graphicx}
\usepackage{dcolumn}
\usepackage{bm}
\usepackage{hyperref}
\usepackage{caption}
\usepackage{subcaption}
\usepackage{float}
\usepackage{soul}

\begin{document}

\title{Spinning metamaterial branes}%
\author{F. E. A. de Souza}
\affiliation{Universidade Estadual do Cear\'{a},
Faculdade de Educa\c{c}\~{a}o, Ci\^{e}ncias e Letras do Sert\~{a}o Central, Quixad\'{a}, Cear\'{a}, Brazil}

\author{F. A. P. Alves-J\'{u}nior}
\email{francisco.artur@univasf.edu.br} 
\affiliation{Universidade Federal do Vale do S\~{a}o Francisco, \textit{Campus} Serra da Capivara, S\~{a}o Raimundo Nonato, PI, Brazil}
\affiliation{Universidade Federal de Campina Grande, Campina Grande, Para\'{i}ba, Brazil}

\author{A. B. Barreto}
\email{adriano.barreto@caxias.ifrs.edu.br}
\affiliation{Instituto Federal de Educa\c{c}\~{a}o, Ci\^{e}ncia e Tecnologia do Rio Grande do Sul (IFRS), \textit{Campus} Caxias do Sul, Brazil}

\author{M. O. Tahim}
\email{}
\affiliation{Universidade Estadual do Cear\'{a},
Faculdade de Educa\c{c}\~{a}o, Ci\^{e}ncias e Letras do Sert\~{a}o Central, Quixad\'{a}, Cear\'{a}, Brazil}
\date{\today}
\begin{abstract}
In this work, we describe new optical metamaterials that simulate spinning particles in distinct brane models. For this purpose, we start from an ansatz for an optical metric that allows us to simulate the behavior of spin $1/2$ particles in metamaterials. A significant advantage of this approach is the possibility of creating two-dimensional or three-dimensional metamaterials, without loss of generality.
\end{abstract}
\maketitle
\section{Introduction}
Optical metamaterials are among the most active frontiers in modern photonics, enabling precise control of light-matter interactions through structural design at the sub-wavelength scale. From early theoretical proposals to recent experimental realizations, they have given rise to phenomena such as negative refraction, superlensing, and optical cloaking \cite{Veselago1968,Pendry2000,Pendry2006,Fang2005,Schurig2006}.

These properties stem from the electromagnetic response of the medium, characterized primarily by its effective permittivity and permeability. Structures such as split-ring resonators (SRRs) \cite{Pendry2000,Pendry2006} and plasmonic nanoantennas \cite{Atwater2010,Kabashin2009} allow precise engineering of these parameters, giving rise to novel optical phenomena, including negative refraction, subwavelength imaging, and metasurface-based wavefront control \cite{Soukoulis2011, Ziolkowski2003, Atwater2010, Kabashin2009, Wang2016, Genevet2017, Phon2020, Huang2024}.

The theoretical foundation for negative-index media was laid by Veselago \cite{Veselago1968}, who predicted materials with simultaneously negative permittivity $ \epsilon $ and permeability $ \mu $; experimental confirmation followed decades later with the first demonstration of negative refraction in metamaterials \cite{Pendry2000,Pendry2006,Smith2000}. 

A parallel and increasingly fruitful line of research uses analogue models to import methods from one area of physics into another. Analogue gravity models simulate general relativistic phenomena, such as event horizons and Hawking radiation, in controllable laboratory systems, including fluids, quantum condensates, and metamaterials \cite{Unruh1981,Visser1998,Steinhauer2016,Leonhardt2009}.

The formal basis for this connection between optics and geometry is the equivalence between Fermat's principle and the geodesic equation, first established by Gordon \cite{Gordon1923} and later generalized by de Felice \cite{deFelice1971}; see also \cite{Visser1998,Leonhardt2009} for modern reviews in the context of analog gravity. Starting from Maxwell's equations in a dielectric medium and taking the short-wavelength (geometric-optics) limit, the wave equation reduces to the eikonal equation,
\begin{equation}
(\nabla S)^2 = \epsilon(x),
\label{eq:eikonal}
\end{equation}
where $ S(x) $ is the optical eikonal function. This equation is equivalent to Fermat's principle in variational form,
\begin{equation}
\delta \int n(x)\,|dx| = 0,
\label{eq:fermat}
\end{equation}
whose extremal curves are geodesics of an effective metric,
\begin{equation}
g_{ij} = n^2(x)\,\delta_{ij},
\label{eq:fermat-metric}
\end{equation}  
built directly from the refractive index of the medium. In other words, light rays in a dielectric medium follow the same equations as free particles in a curved effective spacetime, with the local permittivity playing the role of a metric component. This identification is what allows warped geometry to be read off as an effective permittivity profile, and is the basis of transformation optics and of the use of metamaterials as gravitational analogues \cite{Visser1998,Steinhauer2016,Leonhardt2009}.

Based on this correspondence, Alves-Júnior et al. \cite{alves2023metamaterial} compared the geodesics of massive particles in five-dimensional warped spacetimes with light propagation in metamaterials using geometric optics. In this work, we extend the analogy to spinning particles. We propose an optical metric ansatz based on the Randall-Sundrum braneworld scenario \cite{Randall:1999ee,Randall:1999vf},
\begin{equation}
ds^2 = \epsilon_{\parallel}(w)\eta_{\mu\nu}dx^\mu dx^\nu - \epsilon_\perp\, dw^2,
\label{eq:ansatz}
\end{equation}
where $ w $ is the coordinate along the analogue extra dimension, $\eta_{\mu\nu}$ stands for Minkowski metric, and $ \epsilon_{\parallel} $, $ \epsilon_{\perp} $ are the relative parallel and perpendicular permittivities of the metamaterial.

Following the eikonal correspondence outlined above, the warp factor of any given brane geometry can be directly identified with the metamaterial's parallel permittivity,
\begin{equation}
\epsilon_{\parallel}(w) = e^{2\frac12\ln|{\epsilon_{\parallel}}|} = e^{2\ln|{n_{\parallel}}|} \equiv e^{2A(w)},
\label{eq:identification}
\end{equation}
where we consider the metamaterial as non-magnetic along of the mimic extra dimension ($\mu_{\parallel} = 1,\,\mu_{\perp} = -1 $ \cite{Veselago1968}), then the refractive index is given by \cite{jackson:1998nia, griffiths1999}
$$
n_{\parallel}=\sqrt{\epsilon_{\parallel}},
$$
obeying the Fermat-metric \eqref{eq:fermat-metric}. The confinement of test particles to this geometry then allows us to study the propagation of light that mimics spin-1/2 particles, described classically through Grassmann variables as spinning particles \cite{Casalbuoni:1975bj,Brink:1976uf}. We analyze the resulting effective potential \cite{Dahia:2007ep} for two representative brane profiles — the smooth Gremm model and a deformed-brane model. The spin-dependent term in this potential, arising from the Grassmann variables describing the spinning particle \cite{Souza:2019jqz}, already implies an asymmetric, chirality-dependent confinement; here we show that this asymmetry can be realized explicitly and continuously tuned through the metamaterial's permittivity profile via a single geometric parameter, without requiring an asymmetric brane. This distinguishes our approach from previous work \cite{alves2023metamaterial}, and suggests that two- or three-dimensional metamaterial realizations are possible without loss of generality.

This paper is organized as follows. Section \ref{Spinning Particles} revisits the confinement of spinning particles. Section \ref{seciii} discusses how to realize analogue spinning particles in metamaterial structures, formalizing the eikonal correspondence introduced above. Sections \ref{Smooth Metamaterial Brane} and \ref{Metamaterial deformed branes} present Gremm, smooth, and deformed brane profiles, respectively. Section V summarizes our final observations.
\section{The Motion of Spinning Particles} \label{Spinning Particles}
In this section we use the confinement of test particles as the basis to construct an analogue model of a metamaterial to simulate particles on extra dimensions. 
The confinement of spinning particles in codimension $1$ braneworld was discussed in \cite{Souza:2019jqz}. In this last work, the action takes the following form:
\begin{eqnarray}\label{401}
S=\frac{1}{2}\int\left[E^{-1}g_{PQ}\dot{x}^{P}\dot{x}^{Q}-EM^{2}_{0}-ig_{PQ}\psi^{P}\frac{D\psi^{Q}}{D\tau}\right.\nonumber\\
\left.-i\xi\dot{\xi}-i\chi\left(E^{-1}g_{PQ}\dot{x}^{P}\psi^{Q}+M_{0}\xi\right)\right]d\tau,
\end{eqnarray}
where $\frac{D\psi^{Q}}{D\tau}$
is the covariant derivative of the variable $\psi^{N}$, which is a vector by general coordinate transformations, and $g_{PQ}$ is the analogue optical metric of the five dimensional Randall-Sundrum spacetime \eqref{eq:ansatz}. Here, the indices $P, Q, R, \ldots$ label the components of the mimic five-dimensional Randall-Sundrum spacetime, with $P \equiv P (\mu, w)$, where $\mu = 0, 1, 2, 3$ denotes the four-dimensional spacetime coordinates and $w$ is the extra spatial dimension. In this action, the coordinates $x^P \equiv x^P(x^{\mu}, w)$ and $E$ are commuting variables (c-numbers), and $\psi^{N}\equiv\psi^{N}(\psi^{\mu}, \psi^{w})$, $\xi$ and $\chi$ are anticommuting variables (a-numbers) . The action presented above is invariant by reparameterizations of the world-line parameter $\tau\to\tau'=f(\tau)$ and supersymmetry transformations \cite{Brink:1976uf}. It is verified if the new spin variables modify the effective potential $U_{eff}(w)$ in order to provide confinement \cite{Souza:2019jqz}. From the action \eqref{401}, and taking the line element
\begin{equation}\label{warpmet}    ds^{2}=e^{2A(w)}\eta_{\mu\nu}dx^{\mu}dx^{\nu}+dw^{2},
\end{equation}
the equations can be obtained after the convenient choice of gauge conditions \cite{Brink:1976uf, Souza:2019jqz} with the motion equtions given by
\begin{eqnarray}
&&\frac{D\psi^{P}}{D\tau}=0,\label{409}\\
&&\dot\xi = 0,\label{409-1}\\
&&\frac{D}{D\tau}\left[e^{-2A}\dot{x}^{N}\right]+\frac{i}{2}R^{N}_{\ SQR}\psi^{Q}\psi^{R}\dot{x}^{S}=0,\label{410}
\end{eqnarray}
and the contraints
\begin{eqnarray}
&&g_{PQ}\dot{x}^{P}\dot{x}^{Q}+M_0^2 e^{4A}=0,\label{407}\\
&&g_{PQ}\dot{x}^{P}\psi^{Q}+M_0e^{2A}\xi=0.\label{408}
\end{eqnarray}

The variable $\xi$ is constant \eqref{409-1} and, although it is not possible to understand the variables $\psi^{Q}$ or $\xi$ classically, after quantization, they can be identified with Dirac's gamma matrices \cite{Brink:1976uf}. Equations \eqref{408} and \eqref{409} will describe the spin dynamics, with Eq. \eqref{408} playing the role of the Dirac equation. The geodesic equation \eqref{410} presents a coupling between the spin and the Riemann curvature tensor.


\subsection{Spinning Particle Confinement}
 We are interested in the study of equations for the mimic extra dimension $w$, just as in the case of bosonic particles \cite{alves2023metamaterial}. From equation \eqref{410}, we get the equation for $x^{M}$ given by

\begin{eqnarray}
&&\frac{D}{D\tau}\left[e^{-2A}\dot{x}^{\rho}\right]+i\left[A''\right]\psi^{w}\psi^{\rho}\dot{w}\nonumber\\
&&\qquad+iM_0\psi^{\rho}\xi e^{2A}A'^{2}=0,\label{414a}\\
&&\frac{D}{D\tau}\left[e^{-2A}\dot{w}\right]=iM_{0}\left[A''+A'^{2}\right]e^{2A}\xi\psi^{w}.\label{414b}
\end{eqnarray}
To find the last result, the constraint \eqref{408} was used to eliminate the dependence in $\dot{x}^{\mu}$. After some manipulations, we get
\begin{eqnarray}
&&\frac{d}{d\tau}\left[\dot{x}^{\mu}+i\psi^{w}\psi^{\mu}e^{2A}A'\right]=\frac{dp^{\mu}}{d\tau}=0,\label{conservmod-a}\\
&&\frac{d}{d\tau}\left[e^{-2A}\dot{w}^{2}+M_{0}^{2}e^{2A}-2iM_{0}\xi\psi^{w}_{0}e^{A}A'\right]=0, \label{conservmod-b}
\end{eqnarray}
where we defined the conserved momentum
\begin{equation}\label{supermomentum}
p^{\mu}=\dot{x}^{\mu}+i\psi^{w}\psi^{\mu}e^{2A}A'.
\end{equation}
It is interesting to obtain the equations of motion for test particles in order to understand their behavior along metamaterial directions:
\begin{equation}\label{motioneqmu}
\ddot{x}^{\mu}=iM_{0}\xi\psi^{\mu}e^{4A}A'^{2}-i\psi^{w}\psi^{\mu}e^{2A}A''\dot{w}.
\end{equation}
\begin{figure*}[t]
    \includegraphics[width=0.48\textwidth]{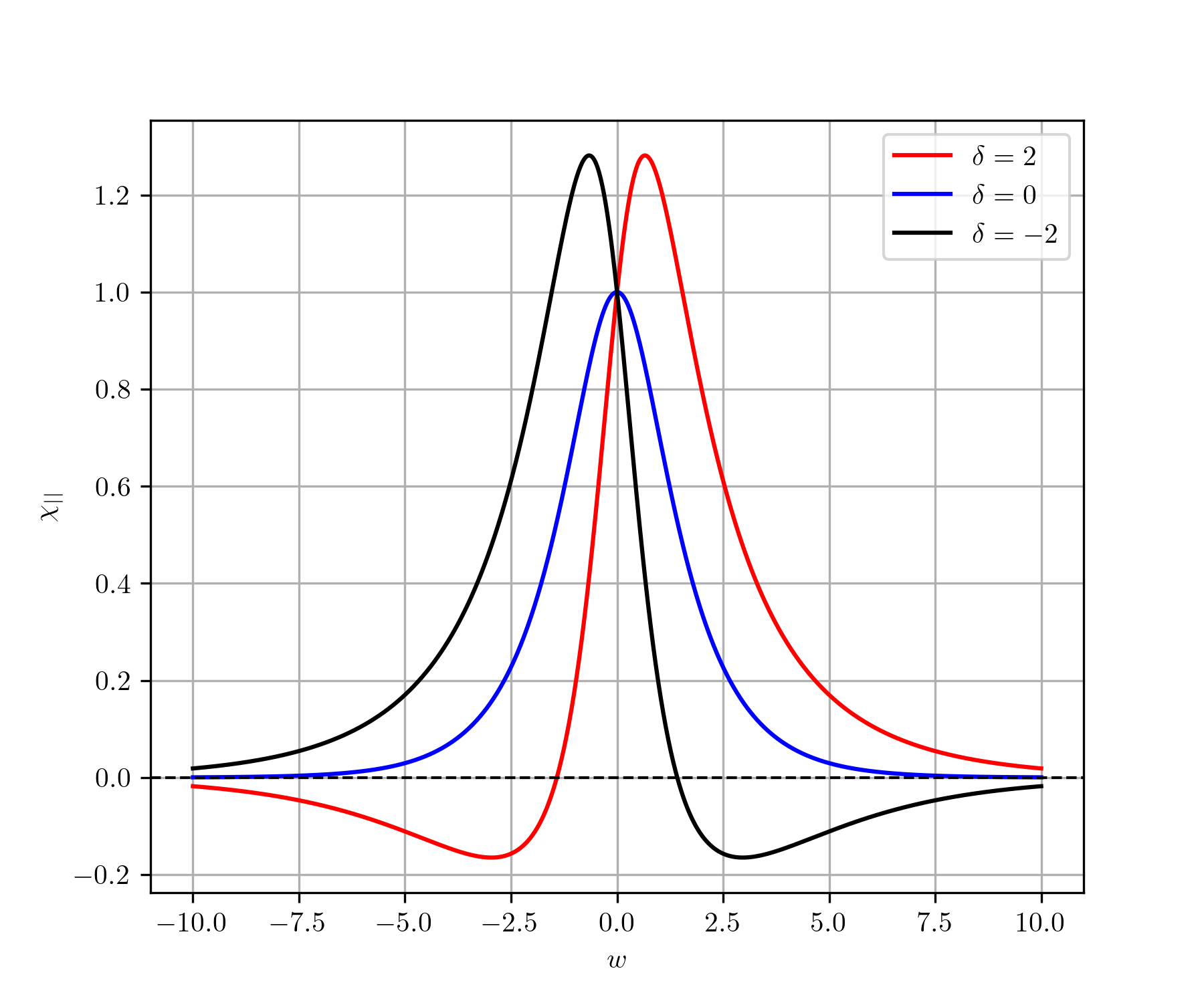}
    \includegraphics[width=0.48\textwidth]{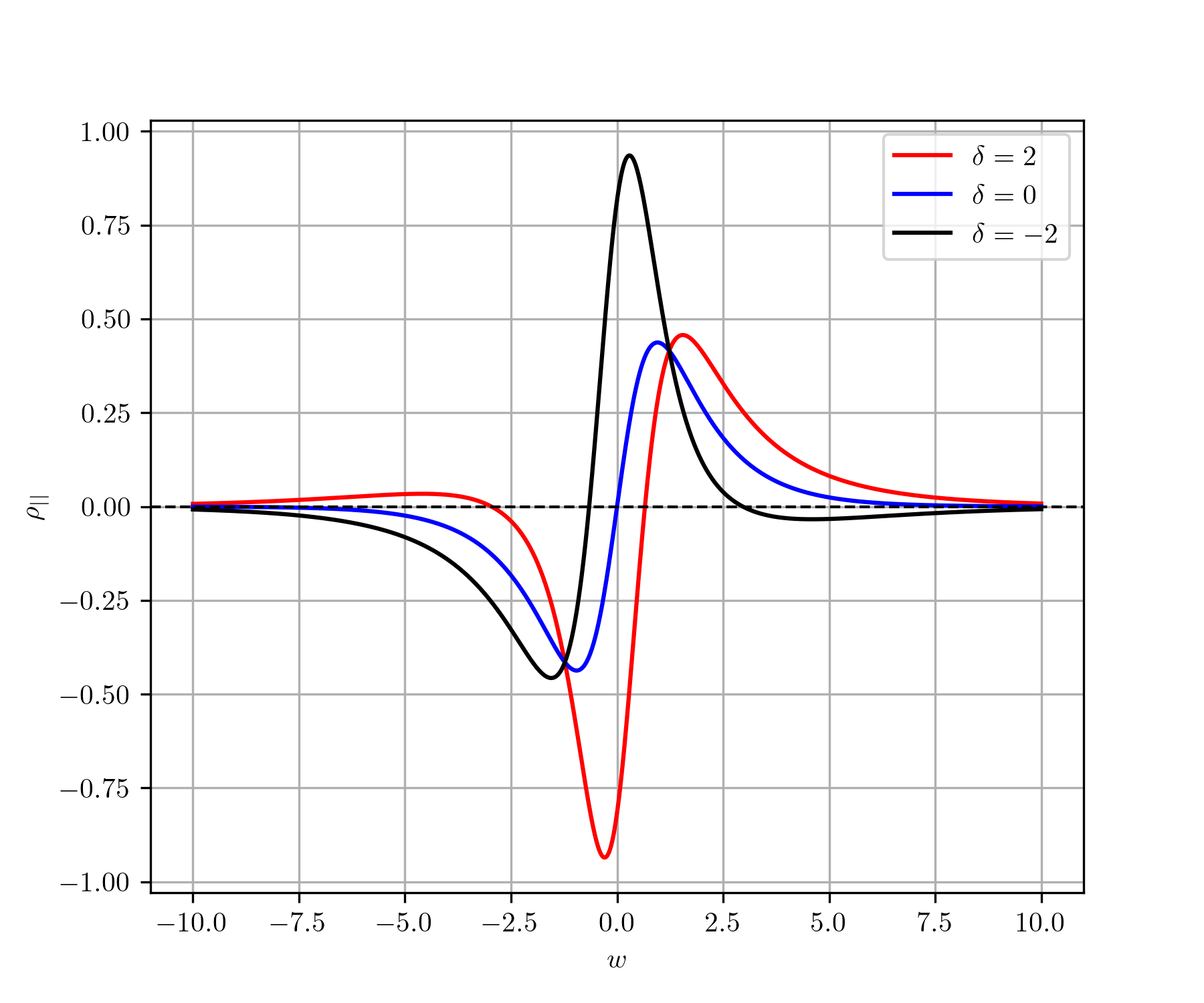}
    \caption{The $\delta \neq 0$ changes the $Z_2$ brane symmetry. We plot the susceptibility component for three different metamaterials for $\delta = 2, 0, -2$. There is an asymmetry for a given permitivity.}\label{fi3}
\end{figure*}
In order to interpret the second constant coming from the equation \eqref{conservmod-b}, we must use the analogue mass constraint and \eqref{supermomentum} to find
\begin{eqnarray}\label{eq:p2-motion}
-p^2=e^{-2A}\dot{w}^{2}+M_{0}^{2}e^{2A}-2iM_{0}\xi\psi^{w}_{0}e^{A}A',\label{424a}
\end{eqnarray}
where $p^2=\eta_{\mu\nu} p^{\mu}p^{\nu}$, $\psi^{w}\xi=\psi^{w}_{0}\xi e^{-A}$ (we already made use in \eqref{407}). Thus we can interpret the term on the right side as an effective potential
\begin{eqnarray}
U_{eff}=M_{0}^{2}\left[e^{2A}-\frac{2i}{M_{0}}\xi\psi^{w}_{0} e^{A}A'\right].\label{424}
\end{eqnarray}
This last result is more useful if we define the effective potential density
\begin{equation}
    u_{eff}=\frac{U_{eff}}{M_{0}^{2}},\label{424:1}
\end{equation}
 as we will see later. When $\psi^{N}$ is zero, the last term in the right-hand side of the above equation is zero: we get the results found previously for a bosonic test particle in \cite{Dahia:2007ep, Souza:2019jqz}. Now, due to the existence of the spin variable, we find a new piece in $u_{eff}$ acting on the particle.  Thus, the spin modify the effective potential, due to the interaction of it with the curvature. With this at hand, we have the possibility of confining a spinning particle in a region near the membrane \cite{Souza:2019jqz}. 
\section{Metamaterial Characterization\label{seciii}}
\begin{figure*}[t]
    \includegraphics[width=0.48\textwidth]{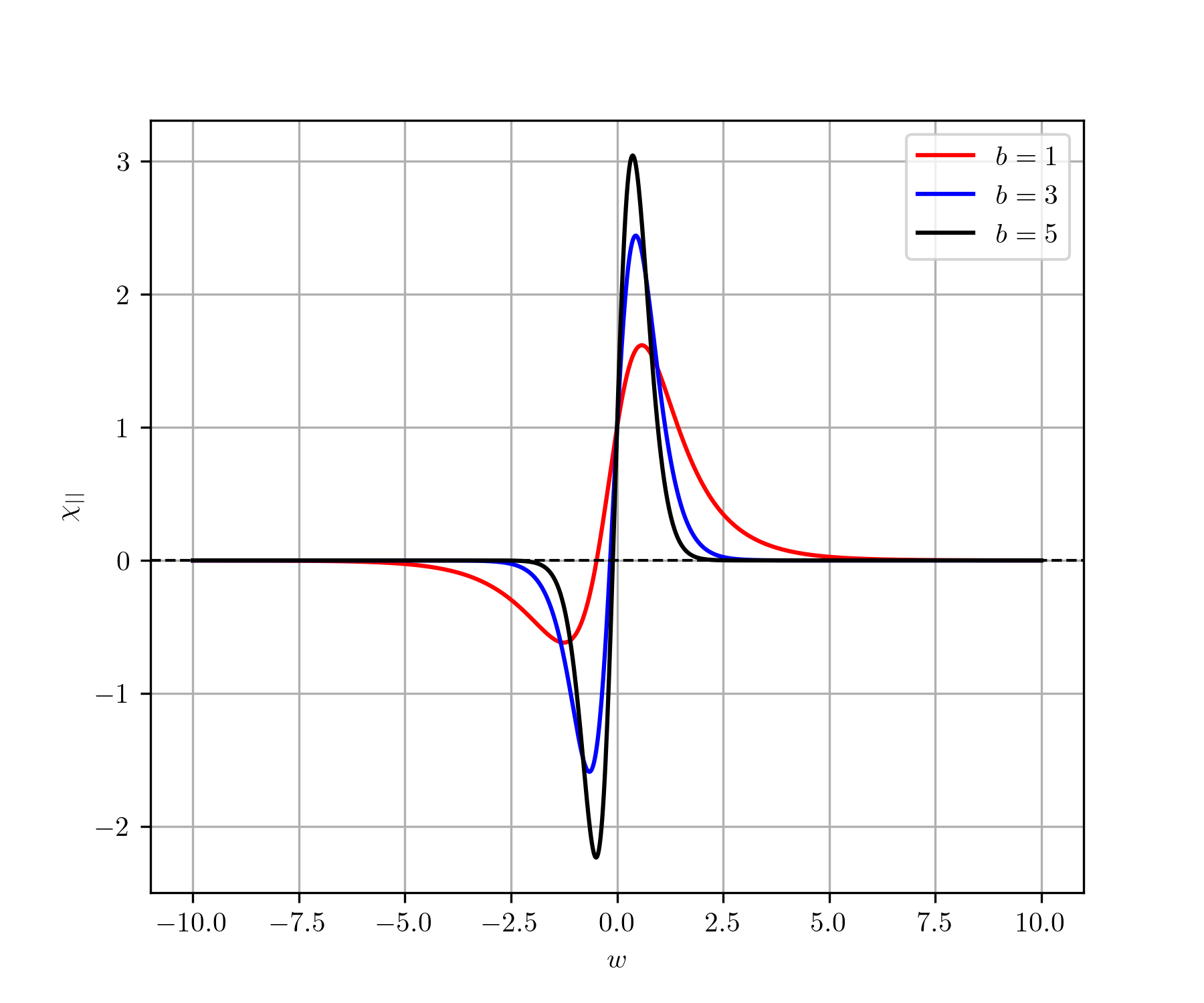}
    \includegraphics[width=0.48\textwidth]{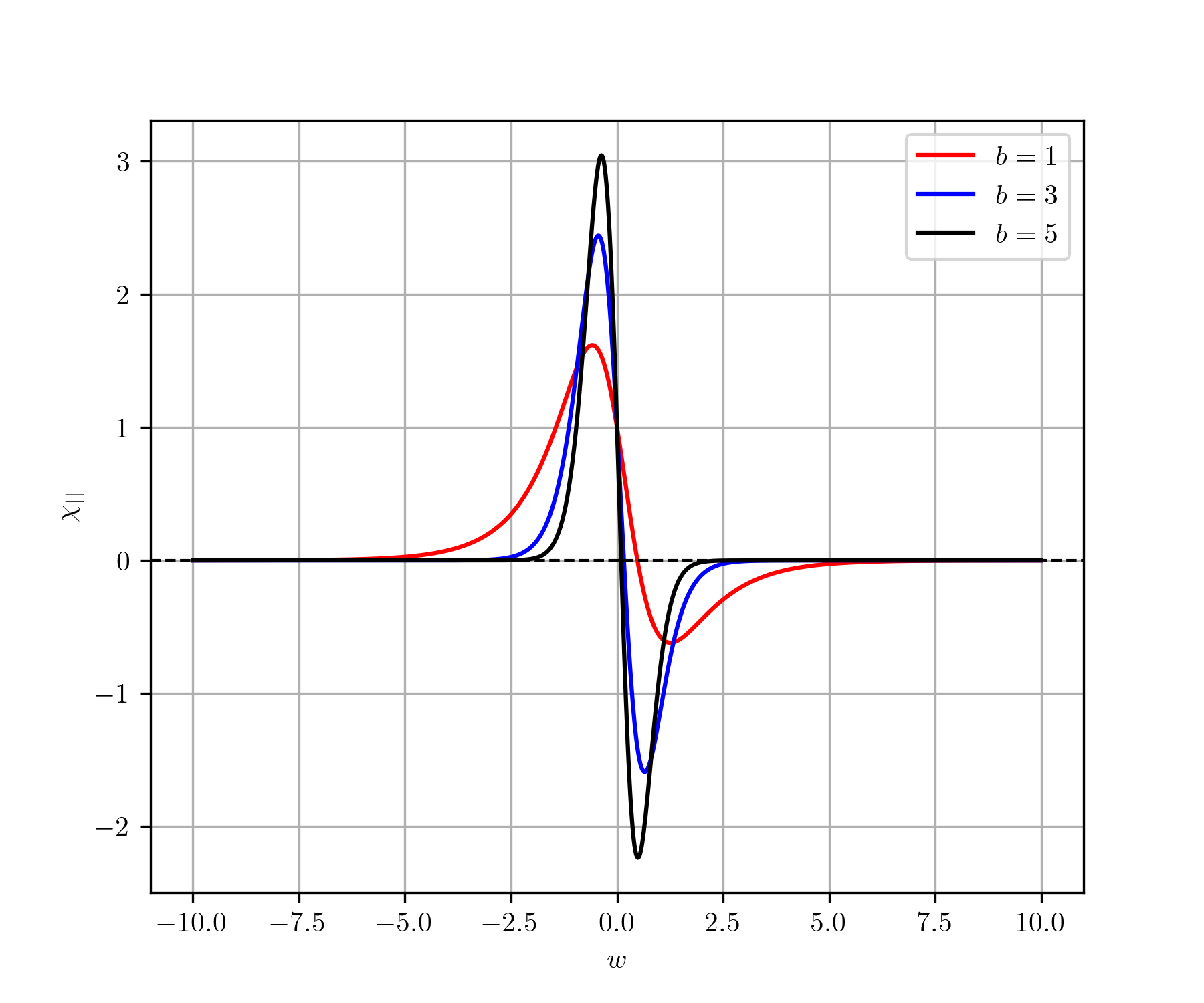}
    \caption{Susceptibility component for three different $b$ with $\delta=2$ (on the left) and $\delta=-2$ (on the right).}
    \label{fig:epsilon1}
\end{figure*}
To start the discussion, we take the analogue extra-dimension line element \eqref{eq:ansatz}. In order to map the extra-dimensional motion the metamaterials should be described as 
\begin{eqnarray}
&\epsilon_{\parallel}&\equiv \epsilon_{\parallel}(w);\label{epsipara}\\
&\epsilon_{\perp}&=-1,\label{epsiperp}
\end{eqnarray}
where $\epsilon_{\parallel}$ works as $e^{2A}$ in \eqref{warpmet}, as mentioned in \eqref{eq:identification}. The Christoffel symbols for metric ansatz \eqref{eq:ansatz} is
\begin{eqnarray}
    &&\Gamma^{\mu}_{\nu w} = \frac12 \frac{\epsilon^{\prime}_{\parallel}}{\epsilon_{\parallel}}\delta^\mu_\nu; \label{sym:ansatz1}\\
    &&\Gamma^{w}_{\mu\nu} = \frac1{2\epsilon_\perp} \frac{\epsilon^{\prime}_{\parallel}}{\epsilon_{\parallel}}g_{\mu\nu}.\label{sym:ansatz2}
\end{eqnarray}
As previously stated, $\epsilon_{\parallel}$ is the relative parallel electrical permittivity and $\epsilon_{\perp}$ is the relative perpendicular electrical permittivity in the Gaussian unit system. Then, we will apply the Hamilton principle to obtain the equations of motion for light moving in a metamaterial (or mimic brane), mainly along the extra dimension, and analyze its behavior. 

Let us build an analogue kinetic energy, as in \cite{Dahia:2007ep, Souza:2019jqz}, along the extra dimension. Applying the Hamilton principle, we obtain the following equations of motion,
\begin{equation}
    \label{eq:main}
 {2\epsilon_{\perp}}\epsilon_{\parallel}\ddot{w}+\frac{\partial\epsilon_{\parallel}}{\partial w}(-1+\epsilon_{\perp}\dot{w}^{2})=0\\
\end{equation}
\begin{eqnarray}  \epsilon_{\parallel}\ddot{x}^{\mu}+\dot{\epsilon}_{\parallel}\dot{x}^{\mu}=0,
\end{eqnarray}
which can be written as the following conserved quantities
\begin{eqnarray}
 &&(-1+\epsilon_{\perp}\dot{w}^{2})\epsilon_{\parallel}=C^{2}(w)\label{conservz}\\ &&\dot{x}^{\mu}\epsilon_{\parallel}=p^{\mu},\label{4moment}
\end{eqnarray}
where \eqref{conservz} is a kinetic energy related to the motion along the extra dimension and \eqref{4moment} is the test particle four-momentum on the mimic brane: it obeys the relation $p^{2}=-C^{2}$. By the relation \eqref{conservz}, $C(w)^{2}=C(w)^{2}\Big{|}_{w=0}$, we obtain
\begin{equation}\label{ueffz}
\epsilon_{\parallel}\dot{w}^{2}=\dot{w}_{0}^{2}-\frac{1}{-\epsilon_{\perp}}({\epsilon_{\parallel}}-1),
\end{equation}
where $\dot{w}_{0}$ might be interpreted as the amount of initial kinetic energy related to the motion along the extra dimension, which is related to the refraction index of the metamaterial. 
The interpretation given is that the optical particle moving in the mimic extra-dimension on the metamaterial is subjected to an effective density $u_{eff}$ given by $u_{eff}=\epsilon_{\parallel}-1$, where we take \eqref{epsiperp}. Note also that this density represents the parallel electric susceptibility of the metamaterial
 \begin{equation}\label{Xeff}
   \chi_{\parallel}=\epsilon_{\parallel}-1. 
\end{equation}
This is an interesting result because we can create new designs for metamaterials based on susceptibility properties \cite{7088589}.
Therefore, if the metamaterial is subjected to an external electric field $\vec{E}=E\hat{w}$, with $E$ constant along the mimic extra-dimension, it will present a polarization, which is determined by the response of the dieletric metamaterial to that external electric field, and it is related to the electric susceptibility \eqref{Xeff}, in such a way that we obtain
 \begin{equation}\label{polpar}
    P_{\parallel}=\chi_{\parallel}E.
 \end{equation}
The parallel polarization is fundamental for understanding the behavior of these structures and then exploring the properties of the metamaterials. But parallel polarization \eqref{polpar} depends on the extra-dimension coordinate, which means that there are bound charges in the metamaterial. Then, there is a parallel linear density of bound charges \cite{jackson:1998nia, griffiths1999}
\begin{equation}\label{boundcharge}
    \rho_{\parallel(b)}=-\frac{\partial}{\partial w}P_{\parallel}=-\frac{\partial\chi_{\parallel}}{\partial w}E,
\end{equation}
which is the analogue of an extra-dimensional fifth force density, $f_{eff}=-\frac{\partial u_{eff}}{\partial w}$, as described in \cite{dahia2003fifth}. It changes along the extra dimension, as seen in \eqref{epsipara}, which justifies the light path along the metamaterial, since we can consider it is undergoing refraction point by point along the extra dimension.
All the light features concerning confinement are a consequence of the variation of the parallel susceptibility, since we can, with \eqref{boundcharge}, evaluate the minimum points in the motion of the particles on the metamaterial. Then, we are able to analyze the properties of metamaterials based on the geometry of the mimic braneworld  \eqref{eq:ansatz}.

\section{Applications}

Let us now apply the method above to reproduce a mimic braneworld and map spinning particles onto a metamaterial. We want an analogue model in which a light ray traveling along the analogue extra dimension reproduces the motion of a spinning particle along the extra dimension in the scenario of the previous section. This requires an analogue correction term accounting for the contribution of the Grassmann variables $\xi\psi^{w}_{0}$ to the effective potential \eqref{424}.

The parallel electric susceptibility of the metamaterial is given by
\begin{equation}\label{epsperp}
    \chi_{\parallel}=e^{2A}\left [1-\delta e^{-A}\frac{dA}{dw}\right ],
\end{equation}
where the spin parameter $\delta$ is 
\begin{equation}\label{eq:prm-delta}
   \delta =  \frac{2i}{M_{0}}\xi\psi^{w}_{0}.
\end{equation}
The susceptibility above must reproduce the analogue extra-dimensional motion of spinning particles in warped geometries.
\begin{figure*}[t]
\includegraphics[width=0.48\textwidth]{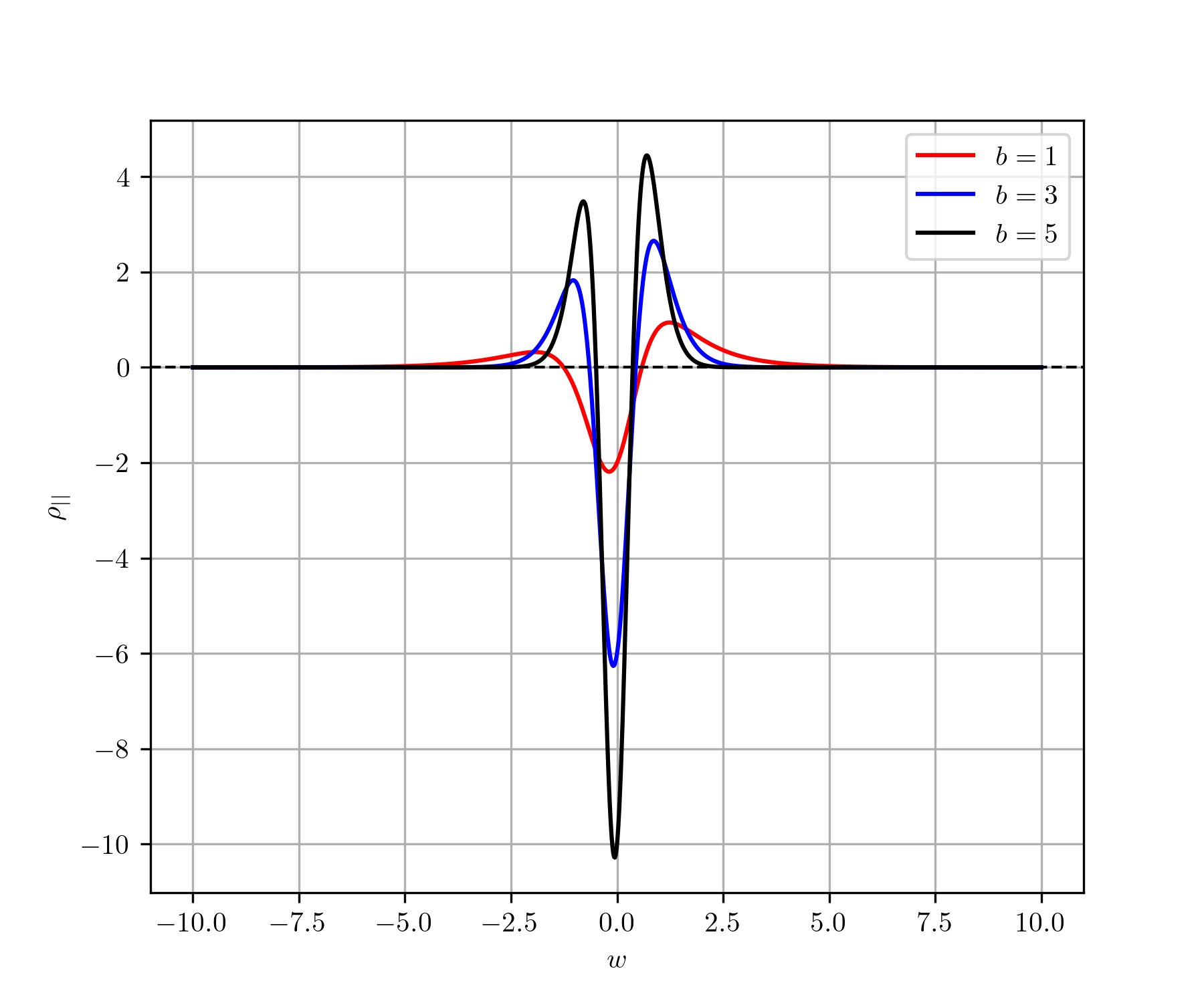}
\includegraphics[width=0.48\textwidth]{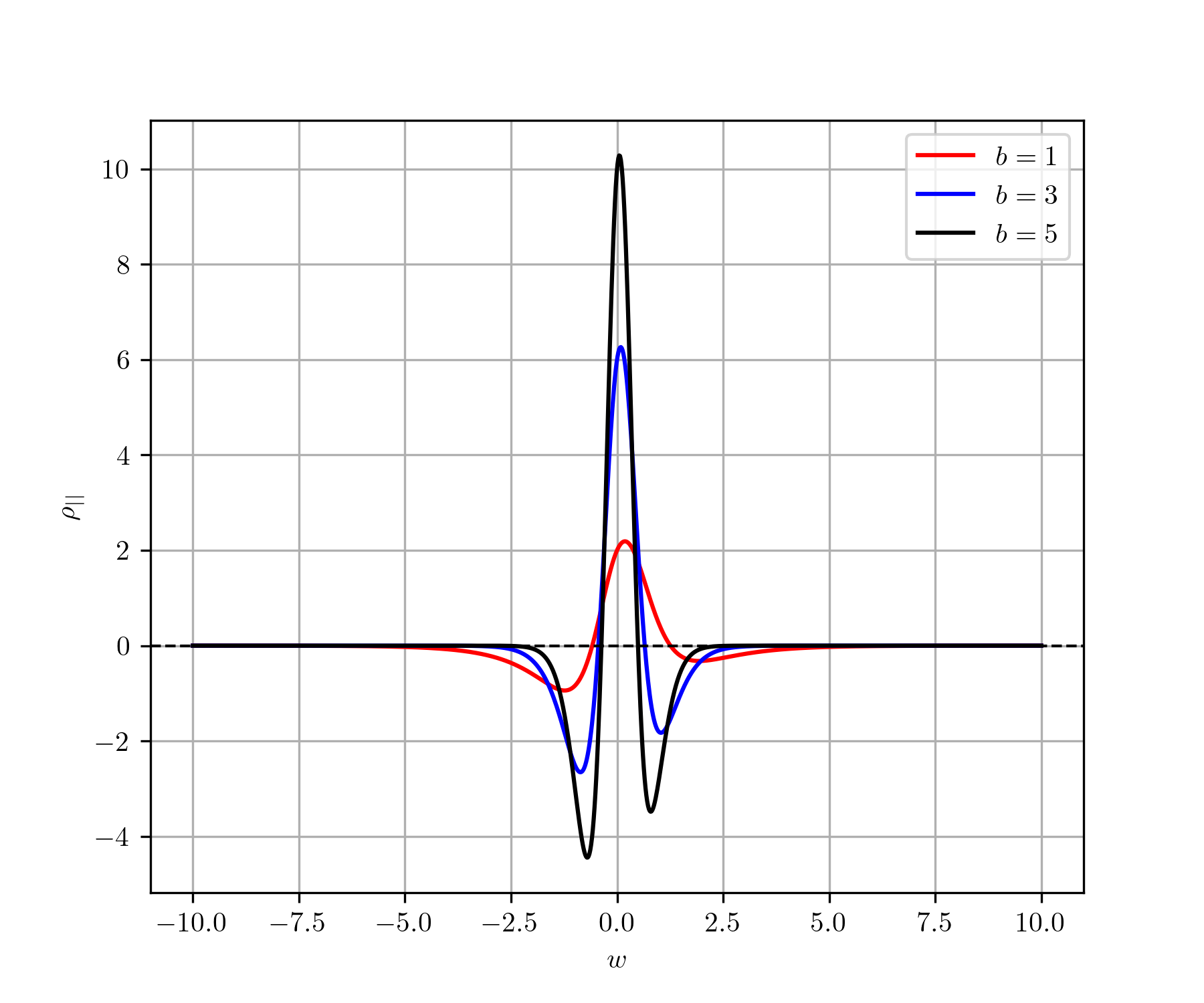}
    \caption{Density component for three different $b$ with $\delta=2$ (on the left) and $\delta=-2$ (on the right).}
    \label{fig:rho1}
\end{figure*}
\subsection{Smooth Metamaterial Brane \label{Smooth Metamaterial Brane}}

Here we illustrate two models of metamaterials for spinning particles. We start with a smooth brane model, known as Gremm model, and then discuss deformed brane model. The Gremm model \cite{gremm2000four} has a warp factor $A(w)=\ln\left(\textrm{sech}^b(w)\right)$, where $b$ is related to the five-dimensional cosmological constant, or equivalently to the curvature at $w\rightarrow\pm\infty$ in Randall-Sundrum models. The analogue metamaterial brane has the susceptibility components
\begin{equation}
    \chi_{\parallel}={\textrm{sech}^{b}(w)\left({\textrm{sech} (w) }^{b}+b\delta\tanh(w)\right)},
\end{equation}
\begin{equation}
    \chi_{\perp}=-2.
\end{equation}

With this susceptibility, light mimics a spinning particle in an extra-dimensional spacetime. Figure \eqref{fi3} shows that, for spinning particles, the parallel electric susceptibility $\chi_{\parallel} $ is not $Z_2$ symmetric, which indicates a new class of asymmetric metamaterial branes. The symmetry is restored for $\delta=0$, where we recover the results of \cite{alves2023metamaterial}. Metamaterials with $\delta>0$ map left-handed spinning particles, and those with $\delta<0$ map right-handed ones. Moreover, one kind of metamaterial can be transformed into the other by changing the side from which the light is applied.

The parallel electric susceptibility has a negative range, $\chi_{\parallel}<0$, as can be seem in figure \eqref{fi3}. Since $\chi_\parallel$ plays the role of the effective potential, this range corresponds to a potential well: light rays whose analogue energy lies below the asymptotic value $\chi_\parallel\to0$ are trapped in it. For $\delta > 0$ ($\delta < 0$) the well lies on the left (right) side of the brane, so left-handed (right-handed) analogue particles are confined on the left (right) side.

Figure \eqref{fig:epsilon1} shows that the metamaterial has a hyperbolic behavior when $\chi_{\parallel}>0$; otherwise, it behaves as an anisotropic medium with negative susceptibility. We can also mimic light particles as spinning particles traveling in a spacetime with a different mimic cosmological constant, or equivalently a different $b$ parameter.
 
\subsubsection{Dynamical system}

A more accurate analysis of the light behavior can be obtained by studying the dynamical system associated with this model \cite{dahia2007warped}. From \eqref{eq:main}, we derive the phase equations:
\begin{equation}
 \dot{w}=p,
\end{equation}
\begin{equation}
    \dot{p}=\frac{1}{2\epsilon_{\perp}}\frac{d\ln(\epsilon_{\parallel})}{dw}(1+p^2).
\end{equation}

To compare with previous results of metamaterial branes \cite{alves2023metamaterial}, we discuss the phase plots. These metamaterial branes have a natural asymmetry due to the spin parameter $\delta$ in \eqref{eq:prm-delta}, whereas in the previous model the asymmetry is caused by the brane definition. This is therefore another way to construct asymmetrical metamaterial branes. We note that the confinement region depends on the $\delta$:  for $\delta<0$ ($\delta>0$) we have right-hand (left-hand) side confinement.

\begin{figure*}[t]
    \centering
    \includegraphics[width=0.48\textwidth]{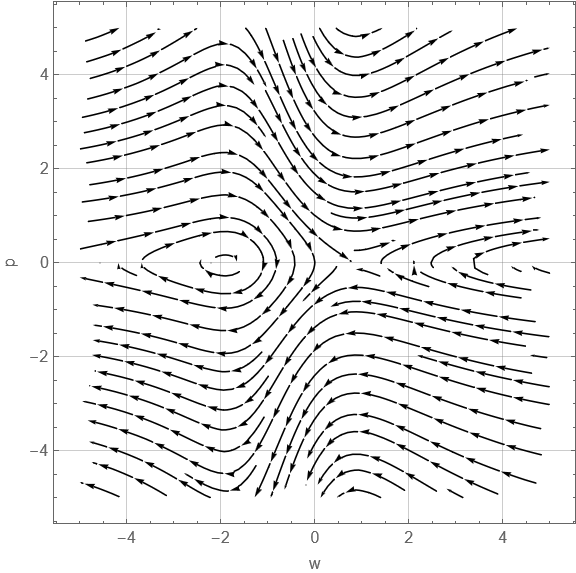}
    \includegraphics[width=0.48\textwidth]{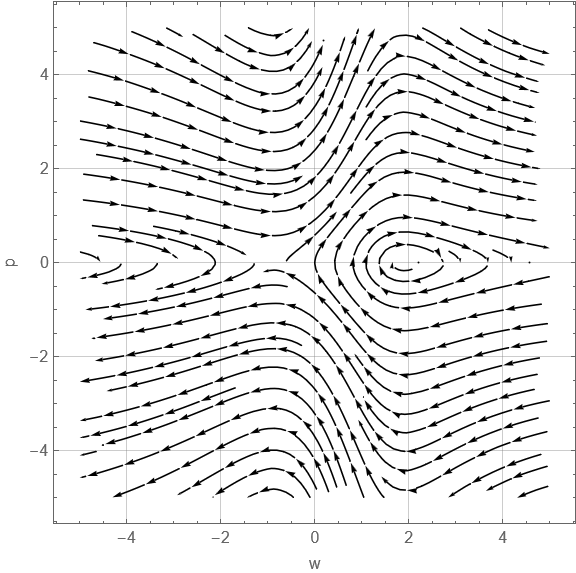}
        \caption{$b=1$, $\delta=2$ (on the left) and $\delta=-2$ (on the right).}
        \label{fig:PPdelta=2e-2}
\end{figure*}

Looking at $\chi_{\parallel}$ in Fig.\eqref{fi3}, we see that for $\delta=0$ we recover the usual results for metamaterial branes. For $\delta\neq 0$, the same material has both positive and negative regions of $\chi_{\parallel}$. The minima correspond to stable equilibrium points (centers), around which light rays can orbit, while the maxima act as unstable points for light rays. This is clear in the phase plot \eqref{fig:PPdelta=2e-2}. Typically, materials have positive susceptibility; materials with  negative susceptibility and related behavior are discussed in literature \cite{castles2020active,strelniker2024possibility}. 
 
The metamaterial must possess a bound charge, with smooth concentration of positive and negative charge concentration in specific regions along the $w$-axis. For $\delta = 0$, there are two peaks: one on the left, with $\rho_{\parallel}<0$, and one on the right, with $\rho_{\parallel}>0$. For $\delta<0$ there are three peaks in an ($N-P-N$) configuration, and for $\delta>0$ there are also three peaks, in a ($P-N-P$) configuration.
\subsection{Metamaterial deformed branes \label{Metamaterial deformed branes}}

The Deformed brane scenario is a model that lead to analytical solutions in thick-branes studies. Unlike other models, in which the energy density of the brane is concentrated on a particular hypersurface, these branes have energy density concentrated, for instance, at two different places. Since there are applications to fermion localization \cite{cruz2009resonances,cruz2011fermions}, here we give the analogue metamaterial interpretation, considering a spinning particle in a deformed-brane metamaterial. To illustrate this, we first recall some of the brane properties. The deformed branes are described by the warp factor 
\begin{equation}\label{defwarp}
    A_p(w)= -\frac{2}{3}\left(\frac{2p^2}{4p^2-1}\right)\ln\left[\textrm{cosh}\left(\frac{w}{p}\right)\right]+F_p(w)
\end{equation}
where
\begin{align*}
   F_p(w)=-\frac{1}{3}\frac{p}{2p+1}\tanh^{2p}\left(\frac{w}{p}\right)\\
+\frac{2}{3}\left(\frac{2p^2}{4p-1}\right)
    \sum_{n=1}^{p-1}  \frac{1}{2n}\tanh^{2n}\left( \frac{w}{p}\right).  
\end{align*}
It is easy to see that $F_p(w)$ works as a correction of the Gremm warp factor. 
For these models $p$ must be an odd number, and as $p$ increases, the brane width increases and the cosmological constants changes as
\begin{equation}
    \Lambda_5=-\frac{9p^2}{(4p^2-1)^2}.
\end{equation}

To generate the metamaterial brane we must substitute the warp factor \eqref{defwarp} into \eqref{epsperp} and obtain 
\begin{equation} 
    \chi_{\parallel}^p=M_0\left(e^{2A_p}-\delta e^{A_p}\frac{d A_p}{dw}\right)\label{eq:susc-p}
\end{equation}
for these models. We then analyze the parallel electrical susceptibility \eqref{eq:susc-p}.
\begin{figure*}[t]
    \centering
    \includegraphics[width=0.48\textwidth]{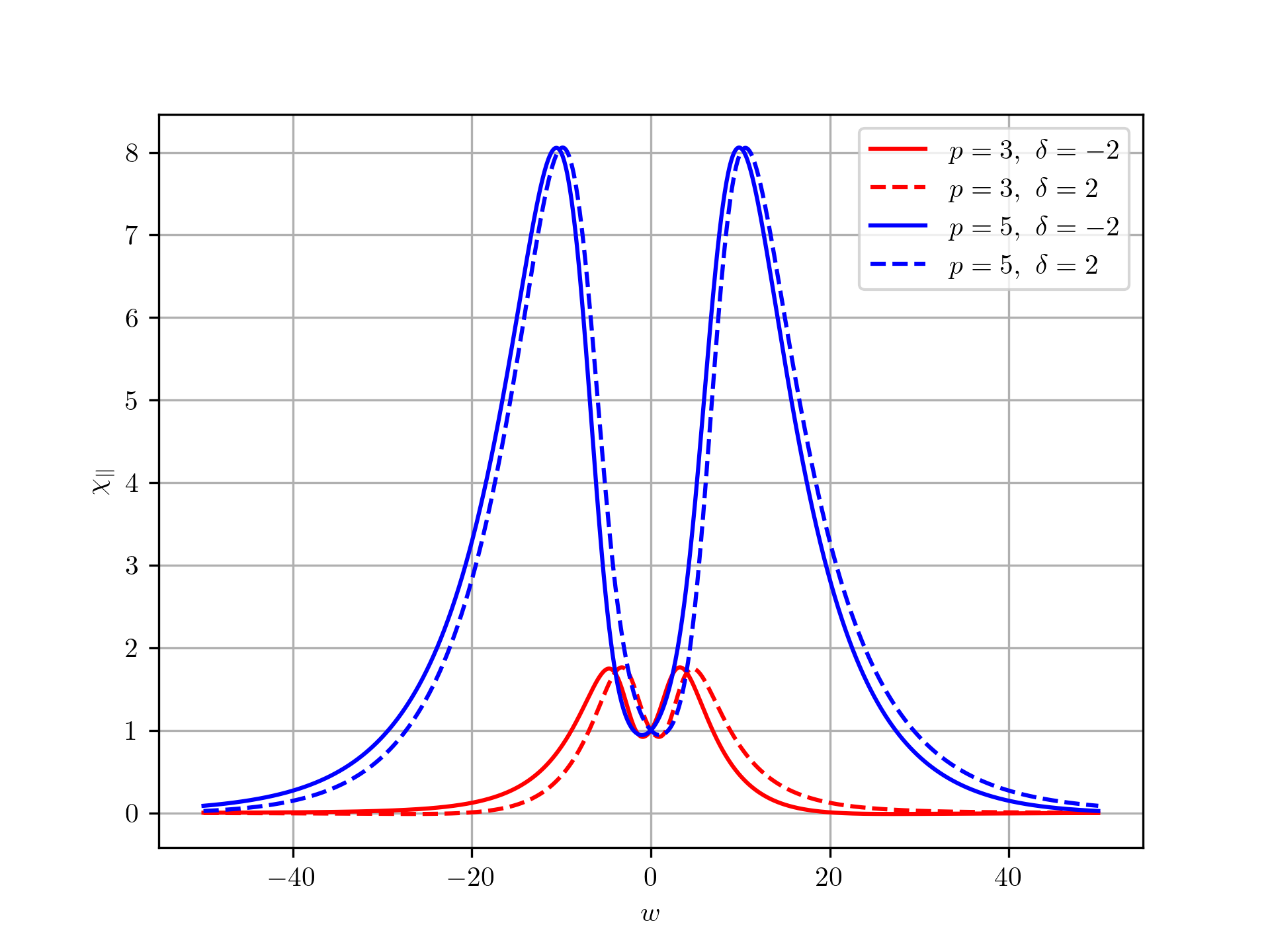}
    \includegraphics[width=0.48\textwidth]{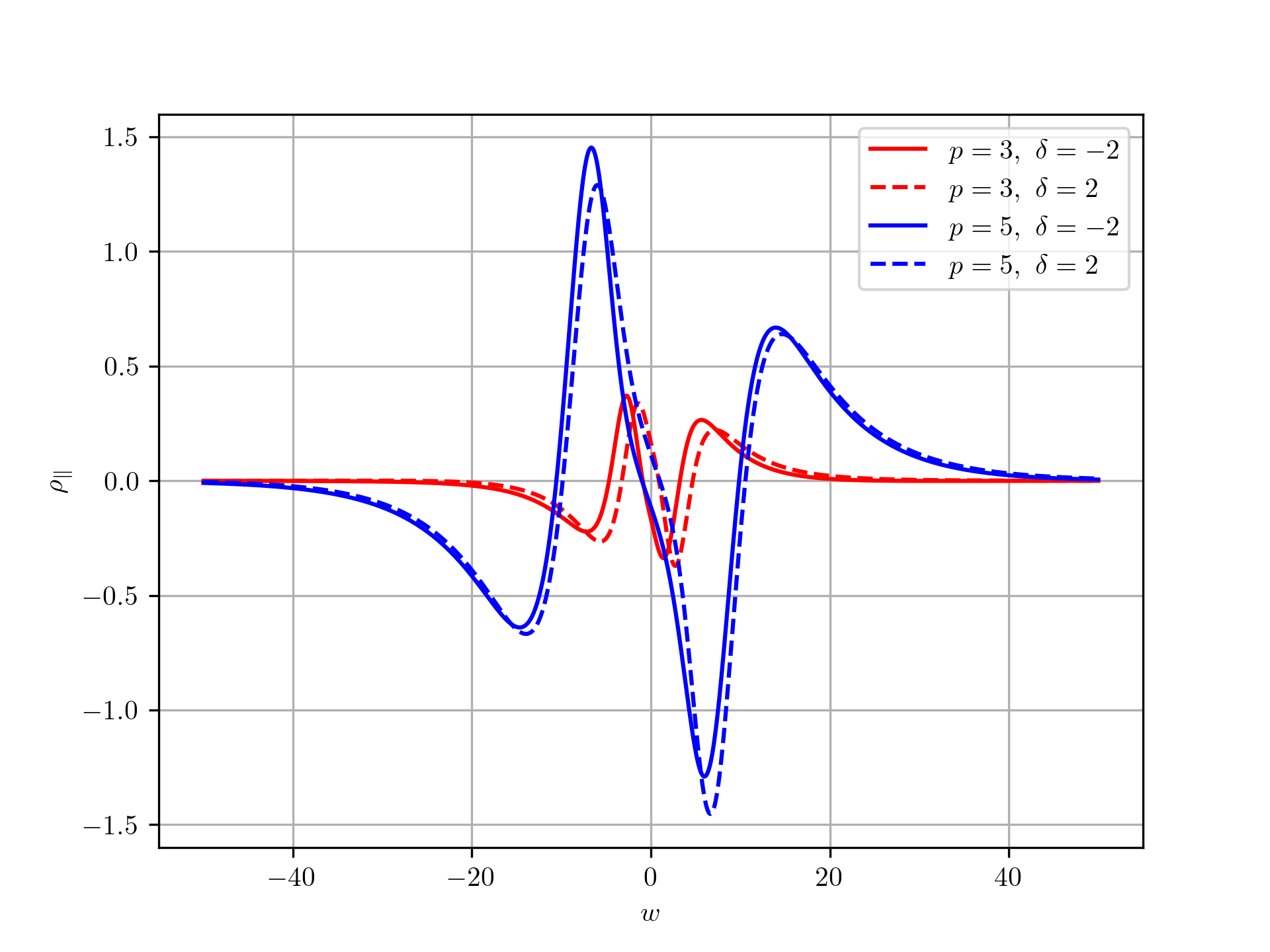}
        \caption{The susceptibility (at right), and density bound charge distribution ( at left) for metamaterial branes with $p> 1$.}
        \label{fig:chi_p}
\end{figure*}
\subsubsection{The Dynamical System.}
The phase-plot method defined in the previous section also applies to deformed-brane materials. Figure \eqref{fig:PP_chi_p} shows that right-handed particles can be confined on the right side of the brane, while left-handed particles can be confined on the left side, and for both phase plots there is two unstable saddle points in between the center point.

Also, this picture shows that the critical points are not perfectly symmetrical. We can also see these behaviors from  susceptibility  profile given at  \eqref{fig:chi_p}, where we can identify that light is confined at the center of the material. The $\delta=0$ case  is related to a metamaterial  that has an attractor region at the center, this means a confinement of light around at w-region for a  well-prepared light ray traveling at the material. If we turn on $\delta>0$, the susceptibility profile is shifted from the center to the right. Otherwise, if $\delta<0$, the susceptibility is shifted to the left. The metamaterial branes with $p$ lower can confine light in a smaller region if compared to those with higher values of $p$. These metamaterials can also confine light without the Yukawa mechanism as in \cite{alves2023metamaterial}. 

The bound charges  form this model, $\rho_{||}$, have a well defined profile, changing the $\delta$ sign just implies a translation, as we can see from \eqref{fig:chi_p}. Also, we have four peaks of the form ($N-P-N-P$), which is different from the previous model configuration.

\section{Final Remarks}

We have built an optical-metamaterial analogue of spin-$1/2$ particles confined on thick braneworlds. Starting from the Randall--Sundrum-type optical metric \eqref{eq:ansatz} and the Grassmann-variable description of the spinning particle, we showed that the spin enters the effective potential \eqref{424:1} through a single curvature-coupled term. This term can be absorbed into the parallel susceptibility of the medium, \eqref{epsipara}, with $\epsilon_\perp=-1$ held fixed. The spin parameter $\delta$ thus acquires a direct optical meaning: it measures the departure of $\chi_p$ from $\mathrm{Z}_2$ symmetry, and its sign selects the side on which light is confined, which we identify with the chirality of the simulated particle.
 
Our main results are the following.  In \cite{alves2023metamaterial} the asymmetry had to be built into the brane. Here, $\mathrm{Z}_2$-symmetric warp factors (Gremm and deformed) already give an asymmetric $\chi_{\parallel}^p$ and bound-charge density whenever $\delta\neq0$, and the spinless results are recovered at $\delta=0$. In the phase portraits, minima of $\chi_{\parallel}^p$ act as points around which light orbits and maxima act as saddle points. Confinement therefore occurs on one side of the brane, set by the sign of $\delta$, while the opposite region repels the rays. This suggests applications to optical cavities. In deformed branes, the odd integer $p$ widens or narrows the region of stable confinement, and $\delta$ shifts it. Together they control both the size and the position of the confinement region. The formalism does not fix the number of spatial dimensions, so two- and three-dimensional realizations are possible, unlike the construction of \cite{alves2023metamaterial}.
 
Some limitations should be kept in mind. The analogy holds at the level
of geometric optics and of the spin-dependent effective potential. It
does not reproduce the quantum spin dynamics of a fermion. Moreover,
$\xi\psi_0^{w}$ is a product of Grassmann variables, so treating
$\delta$ as a real parameter is an effective identification, in which
its sign encodes the chirality. The requirement $\epsilon_\perp=-1$,
together with the profile of $\epsilon_\parallel(w)$, also constrains
any practical design.
 
Several directions follow naturally. The first is to translate the
susceptibility profiles into realizable structures, for instance graded
metal-dielectric layered media, and to test confinement numerically
with full-wave simulations beyond geometric optics. The second is to
explore the similarity we observed between the bound-charge density
$\rho_\parallel$ and the energy density $T_{00}$ of the brane. The
third is to compare the sign of $\delta$ with the chirality-dependent
confinement of fermions on branes, where it is usually introduced
through a Yukawa-type potential. Finally, other thick-brane profiles
can be explored.

\section{Acknowledgements}
 F. E. A. de Souza are thankful
for the financial support provided by the Fundação Cearense de Apoio ao Desenvolvimento Científico e Tecnológico (FUNCAP) through
processes  FPD-0213-00349.01.01/23.
\bibliography{refs}
\newpage
\onecolumngrid
\appendix
\section{Phase-space plots for different values of $p$ and $\delta$}

\begin{figure*}[!h]
    \centering
    \includegraphics[width=0.48\textwidth]{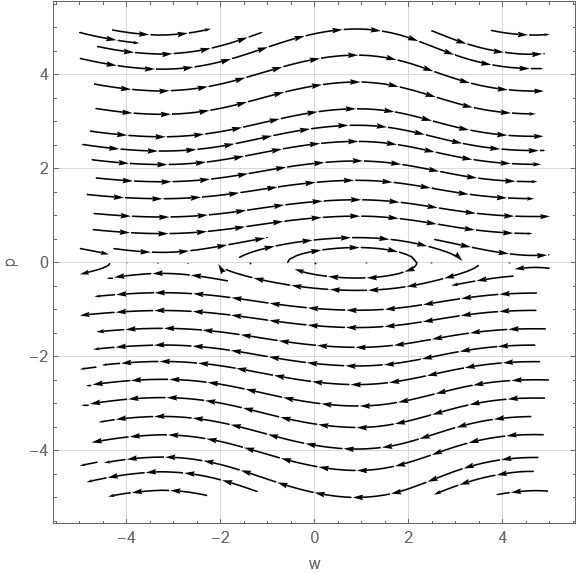}
    \includegraphics[width=0.48\textwidth]{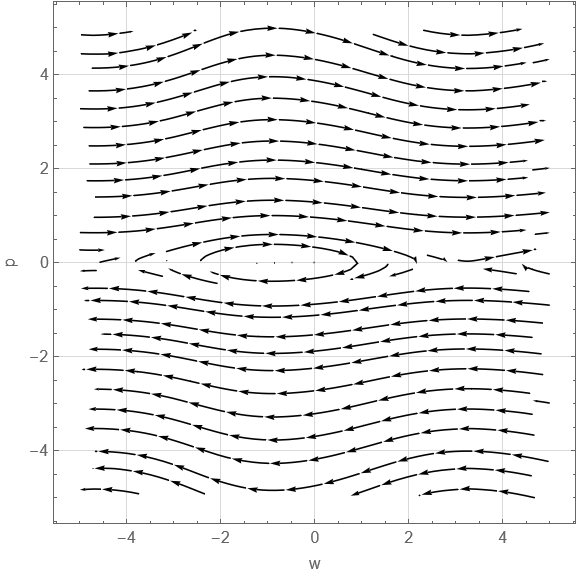}
    \includegraphics[width=0.48\textwidth]{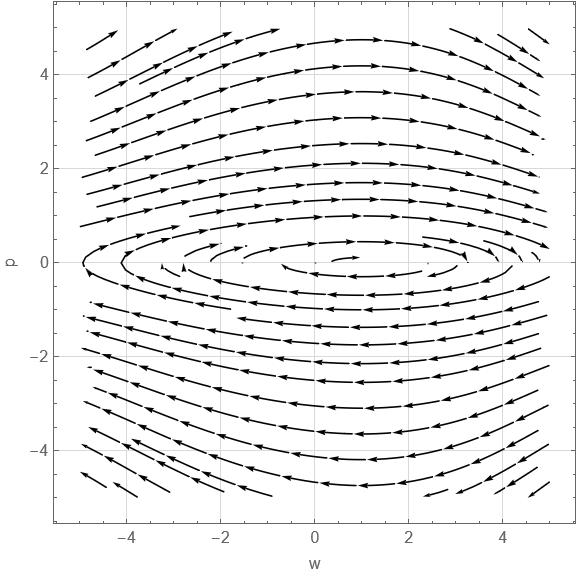}
    \includegraphics[width=0.48\textwidth]{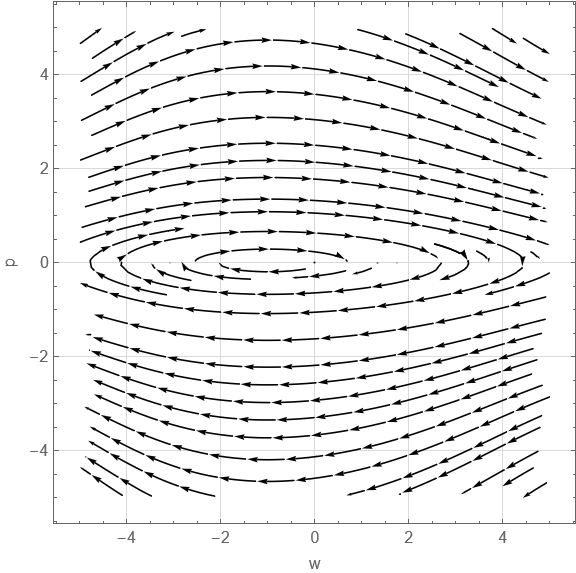}  
        \caption{Phase-space plots for different values of $p$ and $\delta$: top left, ($p = 3$), ($\delta = 2$); top right, ($p = 3$), ($\delta = -2$); bottom left, ($p = 5$), ($\delta = 2$); bottom right, ($p = 5$), ($\delta = -2$).}
        \label{fig:PP_chi_p}
\end{figure*}

\end{document}